\documentclass[preprint,3p,times,twocolumn]{elsarticle}  

\usepackage{amssymb}
\usepackage{amsmath}
\usepackage{upgreek}
\usepackage{enumerate}
\usepackage{lscape}
\usepackage{rotating}
\pdfoutput=1 

\usepackage{hyperref}
\usepackage{lscape} 

\usepackage{lineno}

\journal{Nuclear Instruments and Methods A}

\begin{document}

\begin{frontmatter}



\title{A new approach to photomultiplier tube calibration using Fourier analysis}


\affiliation[a]{organization={Physics Department, National Technical University},
            city={Zografou},
            postcode={15780}, 
            state={Athens},
            country={Greece}}
\affiliation[b]{organization={School of Applied Mathematical and Physics Science, National Technical University},
            city={Zografou},
            postcode={15780}, 
            state={Athens},
            country={Greece}}
            
\author[a]{L. N. Kalousis}\corref{cor1}
\cortext[cor1]{Corresponding author.}
\ead{leonidas.kalousis@gmail.com}
\author[b]{A. Vynias}

\begin{abstract}

In this article a new technique is proposed for the calibration of photomultiplier tubes (PMTs). 
This method does not rely on a specific charge amplification model and it appears to be general and efficient enough to deal with the task of gain determination. 
Additionally, it is faster than the conventional fitting approach. 
We first lay down the asymptotic formula for the magnitude of the Fourier Transform (FT) of the single photoelectron (SPE) charge distribution,
and then show how knowledge of $|\tilde S_{R}(k)|$ can lead to the mean value of the light source ($\mu$) through a simple rescaling of the pedestal. 
Here, it is very important that the standard deviation of the SPE response is larger than that of the pedestal. 
The accuracy of this method was treated using Monte Carlo (MC) data, and we demonstrate that the gain is computed without any significant bias. 
Finally, we analyzed an extensive dataset taken with a Hamamatsu R1408 PMT. 
The results are in good agreement with previous studies. 
We conclude this communication with some general remarks concerning improvements and future applications of this work.
\end{abstract}




\end{frontmatter}

%

%
%

\section{Introduction}
\label{sec:intro}

The purpose of the present article is to continue and extend the work presented in a series of publications that started with Ref.~\cite{me1}. 
In particular, in this reference, a novel numerical method was put forward, that computes the charge response of a photomultiplier tube (PMT) when illuminated by a poissonian light source. 
The approach is based on a Discrete Fourier Transform (DFT) and it is fast and general, so that it can be used in cases where an analytical formula for the PMT response cannot be derived in a closed form. 
It is usually faster and more efficient than the traditional numerical integration~\cite{Smirnov,me2}. 

In Ref.~\cite{me2} the DFT approach was applied to PMTs having a symmetrical \emph{single photoelectron} (SPE) response that can be parameterized by a truncated gaussian. 
For this study, Smirnov's PMT model was employed because of its uniqueness and its generality~\cite{Smirnov}.   
In this work, we seek to apply the DFT machinery to yet another problem. 
Assume that you can characterize the PMT pedestal accurately. 
This is of course easy to do; you just take data with the light source off. 
The pedestal is usually (ignoring dark current) a single gaussian that one can fit and extract its mean and standard deviation. 
The question now is simple: knowing the pedestal, can you use an SPE spectrum and calculate the gain in a model independent way ?

Model independent approaches are rather popular among PMT experts. 
For example, Saldanha \emph{et al.} have further developed the old occupancy technique, treating rigorously uncertainties, and offering a method to compute the gain  in a simple and straightforward manner~\cite{salda}. 
Additionally, Takahashi \emph{et al.} have used the poisson statistics of photoelectron (PE) production and the number of noise events to estimate the mean signal associated with an SPE~\cite{taka}.
This paper presents another technique to deal with the same conundrum. 
Nonetheless, the current approach introduces several new features in PE counting and is able to extract the gain with sufficient accuracy and in a general manner. 

The paper is organized as follows. 
In Section~\ref{sec:asym} we present the realistic response function of a PMT, $S_{R}(x)$, and work out the asymptotic behavior of its Fourier Transform (FT).  
We then demonstrate how knowledge of $|\tilde S_{R}(k)|$ can lead to the mean value of the poissonian light source ($\mu$) through a simple rescaling of the pedestal.   
Once $\mu$ is known one can find the gain using the mean value of an SPE spectrum and the mean of the pedestal. 
In Section~\ref{sec:gain}, toy Monte Carlo (MC) studies were attempted to assess the accuracy and performance of this procedure.
Furthermore, data from one PMT model, the Hamamatsu R1408, were analyzed in Section~\ref{sec:data}. 
We close this article with some general remarks concerning improvements and future applications of this work.

%
%

\section{Asymptotic formula}
\label{sec:asym}
We first note that the realistic 
charge amplification function of a PMT, in response to a poissonian light source, is given by the formula:
\begin{align}
S_{R}(x) = \sum_{n = 0}^{+\infty} P(n; \mu) (S_{n} * B )(x).
\label{eq:sr_1}
\end{align}
$P(n;\mu)$ is the Poisson distribution with mean value $\mu$, and $S_n(x)$ the $n$PE probability density function (PDF).
It is equal to:
\begin{align}
S_n(x)  = \begin{cases}
   \ \quad \updelta (x),       & \text{for}  \ n = 0 \\
   (S*S_{n-1})(x),  & \text{for} \ n \geqslant 1.
   \end{cases}
\label{eq:cases}
\end{align}
$S(x)$ is the SPE response (SPER) and $B(x)$ the pedestal. 
The formulae of eq.~\eqref{eq:sr_1} and \eqref{eq:cases} are derived in Ref.~\cite{me3}, a pedagogical technical note that can be considered as a companion to this volume. 
It covers in detail all the mathematics treated here and uses the same notation. 

The FT of $S_{R}(x)$ is given by the simple equation:
\begin{align}
\tilde S_{R}(k) = \mathrm{e}^{-\mu} \tilde B(k) \mathrm{e}^{ \mu \tilde S(k)},
\label{eq:ft_sr}
\end{align}
as it is explained (again) in Ref.~\cite{me3}. $\tilde S(k)$ is of course the FT of $S(x)$. 
In general, we always denote with the tilde symbol the FT of the corresponding function.
The pedestal (ignoring dark current) is usually a shifted gaussian over a mean value $Q_0$. 
\begin{align}
B(x) = \frac{1}{\sqrt{2\pi}\sigma_0} \mathrm{e}^{ - \frac{( x - Q_0 )^2}{2\sigma_0^2}}
\label{eq:ped}
\end{align}
$\sigma_0$ describes the charge smearing induced by the electronic noise. 
Both $Q_0$ and $\sigma_0$ can be computed from a pedestal run with the light source off. 
This is what Saldanha \emph{et al.} call blank data~\cite{salda}. 

Now, the FT of $B(x)$ can be calculated analytically using eq.~\eqref{eq:ped} and the result is:
\begin{align}
\tilde B(k) = \mathrm{e}^{-\frac{ \sigma_0^2}{2} k^2} \mathrm{e}^{- i Q_0 k}. 
\label{eq:ped_ft0}
\end{align}
On the other hand, using eq.~\ref{eq:ft_sr} and \eqref{eq:ped_ft0} one can work out the magnitude of  $\tilde S_{R}(k)$ after a few lines of elementary algebra. 
\begin{align}
|\tilde S_{R}(k) | = \mathrm {e}^{-\mu} \mathrm{e}^{-\frac{ \sigma_0^2}{2} k^2}  \mathrm{e}^{ \mu \Re [ \tilde S(k)] }
\label{eq:mag_sr}
\end{align}
Note, and this is important, that $Q_0$ and $\Im [ \tilde S(k) ]$ have dropped from eq.~\eqref{eq:mag_sr}. 
Now, if $S(x)$ is normalized to one (as it should), $\tilde S(k)$ is expected to fall rapidly at large $k$ by virtue of the Riemann-Lebesgue lemma~\cite{lemma}. 
\begin{align}
\lim_{k \to +\infty }  \tilde S(k) \simeq 0
\label{eq:ft_lim}
\end{align}
As a matter of fact, one does not need to reach very large values of $k$ for eq.~\eqref{eq:ft_lim} to be satisfied.  
If we assume that $S(x)$ has larger dispersion than $B(x)$,\footnote{A reasonable assumption that holds for every test bench.} 
we can anticipate (in the inverse Fourier space) that $\Re[ \tilde S(k) ]$ should fall much faster than $| \tilde B(k) |$. 

Let us denote with $\sigma_G$ the standard deviation of $S(x)$; that is the resolution over the gain. 
If the inequality holds:
\begin{align}
\frac{3}{\sigma_G} < \frac{1}{\sigma_0},
\label{eq:basic_ineq0}
\end{align}
then one can be certain that $\mathrm{e}^{ \mu \Re [ \tilde S(k)] }$ will approach unity for $k>1/\sigma_0$, since this region covers (roughly) three standard deviations of $1/\sigma_G$.~\footnote{
Approximately $1/\sigma_G$ should give the correct order of magnitude for the standard deviation of $\Re[ \tilde S(k) ]$.}
In this way, one can readily derive the following asymptotic formula for the magnitude of $\tilde S_{R}(k)$:
\begin{align}
 | \tilde S_{R}(k) | \rightarrow \mathrm{e}^{-\mu} \mathrm{e}^{-\frac{ \sigma_0^2}{2} k^2},
\label{eq:asym1}
\end{align}
for $k> 1/\sigma_0$. 
Note that this is a gaussian centered at zero, with standard deviation $1/\sigma_0$, and multiplied by the $\mathrm{e}^{-\mu}$ factor. 
Of course, $\sigma_0$ can be found through a pedestal run with the light source off. 
Note also, that $\sigma_G$ can be calculated beforehand, using the occupancy method~\cite{salda}, and one can check whether ineq.~\ref{eq:basic_ineq0} holds before he or she proceeds. 
For all cases treated in this article this was the case. 

What is a rather interesting corollary, that follows directly from eq.~\eqref{eq:asym1}, 
 is the fact that a simple inspection of the asymptotic behavior of  $| \tilde S_{R}(k) |$ gives direct access to the mean value of the Poisson distribution $\mu$. 
In this publication, we exploited this result to calculate both $\mu$ and the gain ($G$).

%
%

\section{Estimation of $\mu$}
\label{sec:est}

To motivate the algorithm developed to estimate $\mu$, we generated here several toy MC data. 
The SPE model that we employed was based on a combination of an exponential plus a gamma function:
\begin{align}
S(x) =   & \ w \alpha \mathrm{e}^{-\alpha x } H(x)   \nonumber \\ & +  ( 1 - w ) \lambda (1+ \theta ) \frac{[ \lambda (1+ \theta ) x ]^\theta }{\Gamma (1+\theta) } \mathrm{e}^{ - \lambda (1+ \theta ) x } H( x ).
\label{eq:polya}
\end{align}
This is the model first presented in Ref.~\cite{me1}.  
The purely exponential term (the first term) is absolutely necessary to describe the amplification of PEs that miss the first dynode or photons that convert on the first dynode. 
The slope of the exponential is $\alpha$ and the $w$ pre-factor parametrizes the probability for this to happen. 
The second term (gamma function) describes the charge amplification of the full dynode structure. 
 
\begin{figure}[!t]
\centering
\includegraphics[width=8.8cm, height=5.05cm]{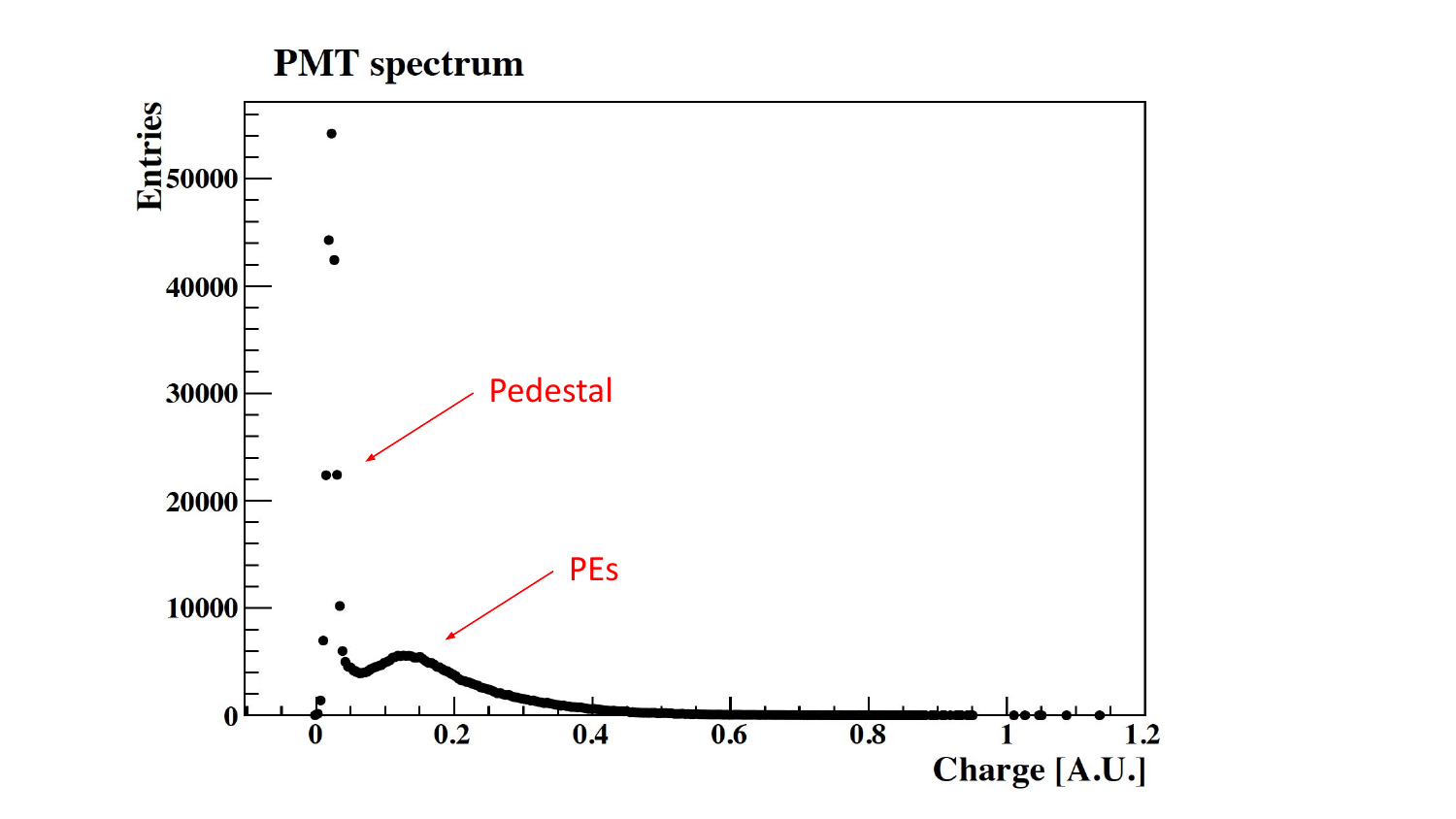} \\
\caption{Example of an SPE histogram.}
\label{fig:spe_spec}
\end{figure}

 The true parameters of $B(x)$ and $S(x)$ were those detailed in Ref.~\cite{me3}. 
 Of course, $B(x)$ is given by eq.~\eqref{eq:ped} and $S(x)$ by eq.~\eqref{eq:polya}. 
 The algorithm for fake data production has been discussed in Ref.~\cite{me2,me3} and it will not be repeated here. 
 Fig.~\ref{fig:spe_spec} shows an example of an MC spectrum produced by the procedure outlined in these references and with 5.0~10$^5$ entries. 
 This was made with $\mu=1$. 
 One sees in this figure, a large peak around zero, that corresponds to pedestal noise.  
 Second, at larger charge values a smaller peak is shown that corresponds to contributions from various PEs. 
 Note that the spectrum does not have a sharp top at the SPE point,
 but quite to the contrary, the various PEs are seriously entangled as it is mentioned also in Ref.~\cite{me1}. 

\begin{figure}[!t]
\centering
\includegraphics[width=7.5cm, height=5.25cm]{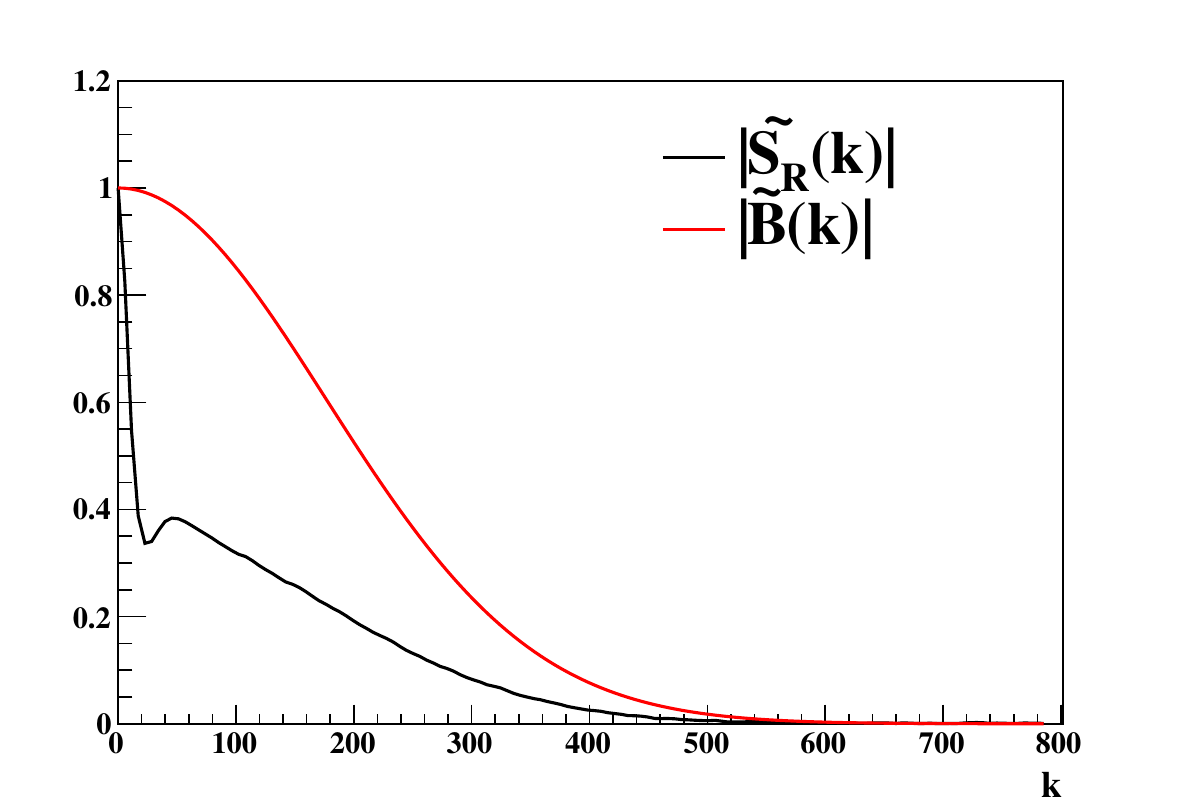} \\
\includegraphics[width=7.5cm, height=5.25cm]{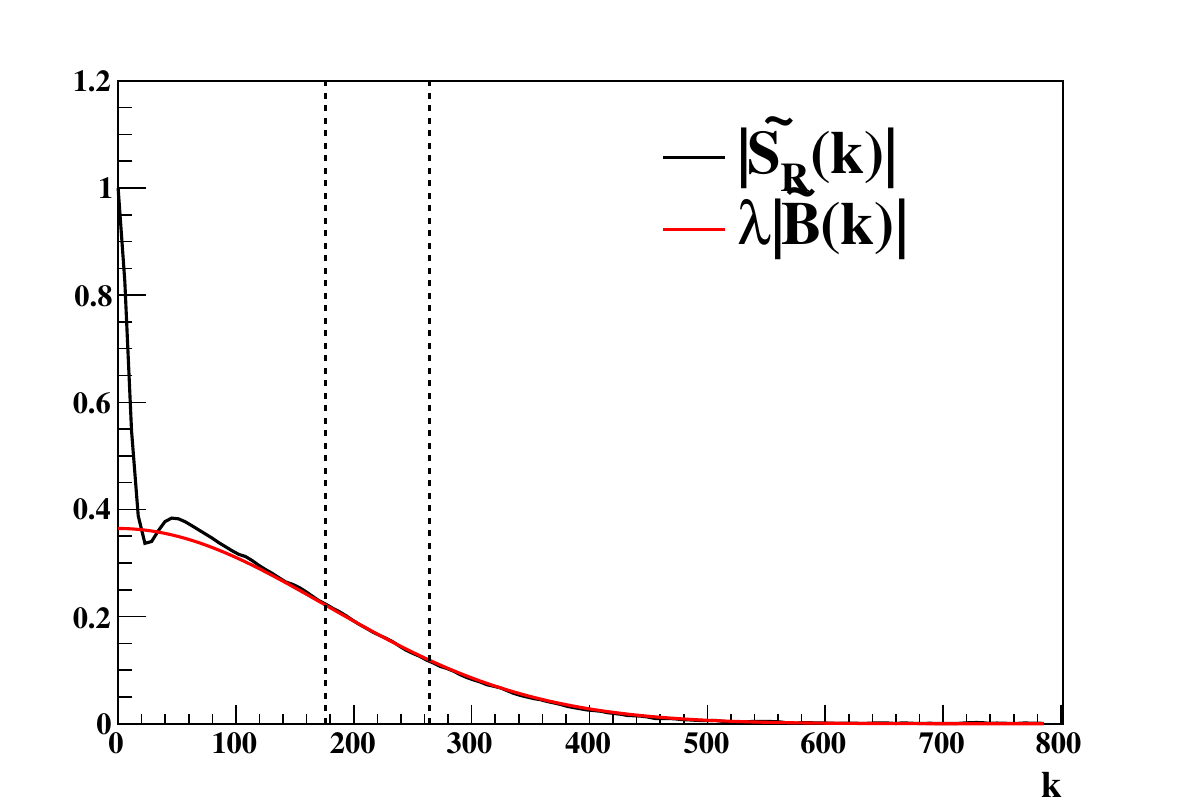} 
\caption{Top figure shows $|\tilde S_{R}(k) |$ (black) together with the pedestal gaussian $|\tilde B(k) |$ (red). 
Bottom figure shows the scaled pedestal together with the $k_1$ and $k_2$ values (black dashed lines). }
\label{fig:amp_sr}
\end{figure}

The complex parts of $\tilde S_{R}(k)$ were computed utilizing the entries of the SPE histogram and a Discrete Fourier Transform (DFT). 
For this purpose the well-known \texttt{C} library \texttt{FFTW} was employed~\cite{fftw}.
Bear in mind that these calculations are expected to be fast owing to the Fast Fourier Transform (FFT) algorithms implemented in \texttt{FFTW}. 
Fig.~\ref{fig:amp_sr} (top) shows $|\tilde S_{R}(k) |$ in black, together with the pedestal gaussian $|\tilde B(k) |$ in red.  
Note, that before every toy MC a pedestal run was simulated with 10$^4$ entries to find $Q_0$ and $\sigma_0$.
The red curve was calculated using the analytical formula of eq.~\eqref{eq:ped_ft0}. 

It should be obvious from our previous discussion that in the $k>1/\sigma_0$ region, both distributions should differ by a common scaling factor ($\lambda$). 
Now, we isolated an interval of $k$ between ($k_1, k_2$) that we can expect the black and red curves to deviate by this overall normalization. 
Of course $k_1$ can be chosen to be:
\begin{align}
k_1 = \frac{1}{\sigma_0}. 
\label{eq:k1}
\end{align}
One the the other hand, $k_2$ was set equal to:
\begin{align}
k_2 = \frac{1.5}{\sigma_0}. 
\label{eq:k2}
\end{align}
In particular, $k_2$ has to be larger than $k_1$ but not that large, since for small values of the pedestal gaussian it is known that the FFT algorithm returns numbers with significant errors.  
This is a feature known to image processing experts~\cite{image}. 
In general the results do not depend strongly on the choice of $k_2$. 
Like this $k_2$ covers a region of one and a half sigmas. 

Fig.~\ref{fig:amp_sr} (bottom) shows $|\tilde S_{R}(k)|$ together with the scaled pedestal (solid red) according to the number of entries that fall in the $(k_1, k_2)$ interval. 
The black dashed lines show $k_1$ and $k_2$. 
It is evident that both curves agree very well for $k>k_1$. 
In the inverse Fourier space, signal and background are more separated than in the normal charge space.  
Additionally, the scaling factor $\lambda$ gives $\mu$ through the equation:
\begin{align}
\mu = - \ln ( \lambda ). 
\label{eq:la}
\end{align} 
So, after a long  and technical  digression we succeeded in estimating the poissonian mean $\mu$ using the DFT formalism. 

\begin{figure}[!t]
\centering
\includegraphics[width=7.5cm, height=5.25cm]{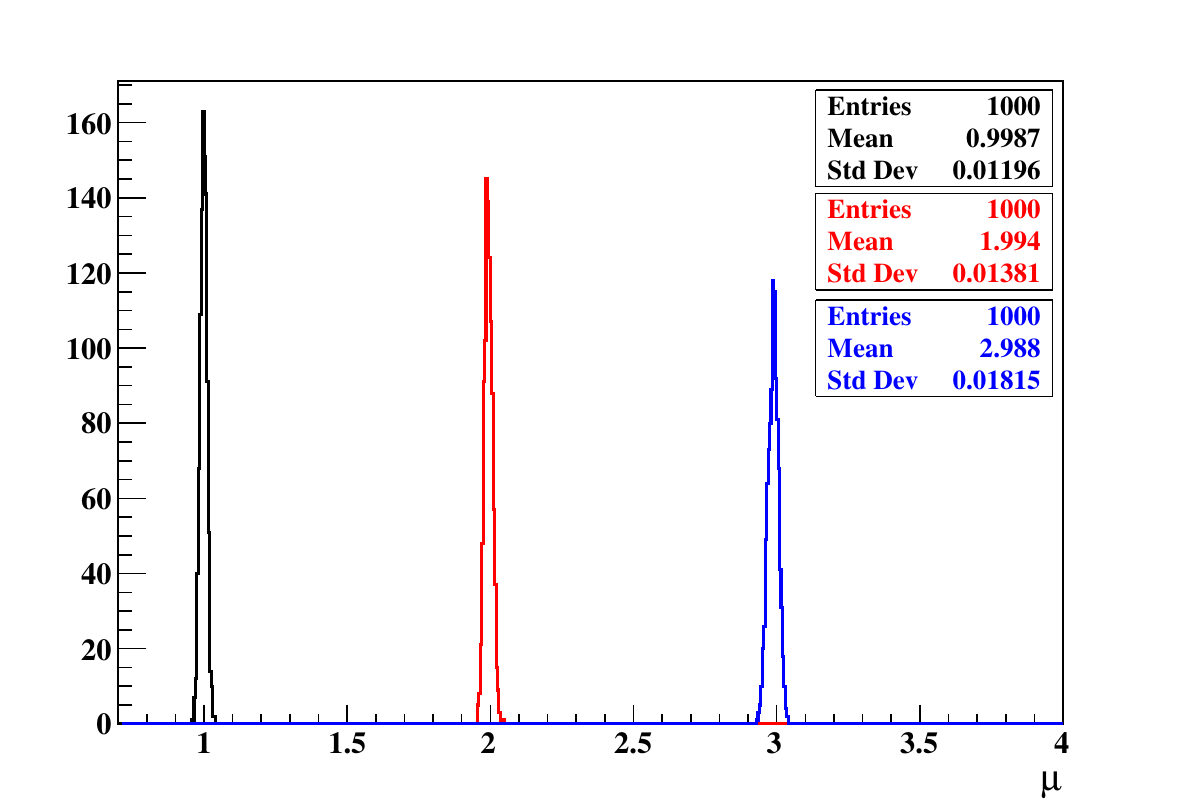} \\
\includegraphics[width=7.5cm, height=5.25cm]{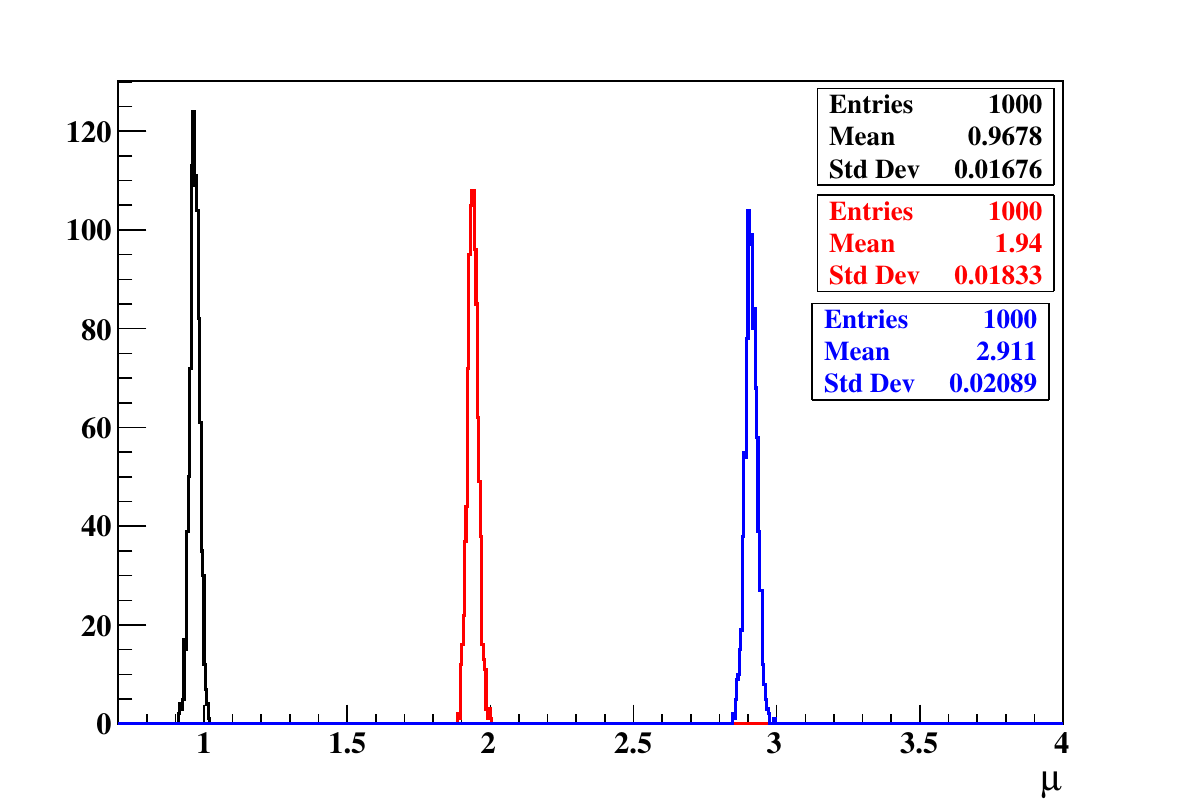} 
\caption{$\mu$ estimation using the DFT scaling technique  (top) and for three different values of $\mu$ = 1 (black), 2 (red) and 3 (blue). 
Bottom figure shows the same results utilizing the occupancy method. }
\label{fig:mu_est}
\end{figure}

To assess the accuracy of this method, we generated 10$^3$ fake experiments and calculated $\mu$ utilizing eq.~\eqref{eq:la}. 
We did so for three different values of true $\mu$. The results of this exercise are shown in Fig.~\ref{fig:mu_est} (top). 
One sees that this DFT technique can derive $\mu$ with a very small bias and with a resolution of a few percent. 
For comparison purposes, we did the same job using the occupancy approach detailed in Ref.~\cite{salda}.  
We remind the reader that the occupancy method computes $\mu$ by integrating the SPE spectrum from $-\infty$ to a threshold value that includes $f$ \% of the pedestal.  
This threshold value can be found using blank data. 
Like this $\mu$ is equal to:
\begin{align}
\mu = - \ln \left( \frac{N_T}{f N_{tot} } \right),
\label{eq:la2}
\end{align} 
where $N_T$ are the entries below threshold, and $N_{tot}$ the total number of entries in the SPE histogram. 
The results are shown in Fig.~\ref{fig:mu_est} (bottom). 
One observes that the DFT method proposed in this article, outperforms the occupancy giving smaller bias in the determination of $\mu$ and a smaller resolution.\footnote{Albeit by a small margin.}

%
%

\section{Gain determination}
\label{sec:gain}

Once $\mu$ is known, the gain ($G$) can be calculated utilizing the simple formula:
\begin{align}
G = \frac{Q_R - Q_0}{\mu}.
\label{eq:gain}
\end{align} 
$Q_R$ is the mean value of the SPE histogram and $Q_0$ the mean of the pedestal. 
Eq.~\eqref{eq:gain} is proven in Ref.~\cite{salda,me3}. 
Note that both methods, the occupancy and the DFT method proposed here, are using the same equation to compute the gain. 
Only the estimation of $\mu$ is different, along the lines explained in the previous section.   

To asses the accuracy of these techniques to determine $G$, in our usual fashion, we attempted a MC study. 
SPE spectra were generated using the parametrization described in Section~\ref{sec:est}. 
Different values of injected $\mu$ were tried inside the 0.5 $-$ 3.0 interval, and with a step of 0.5 PEs. 
For comparison purposes we analyzed the simulated data using also the conventional fitting approach, Ref.~\cite{me3}. 
This is the method presented in the original Bellamy \emph{et al.} publication~\cite{Bellamy}.

SPE histograms of 5.0~10$^5$ entries were produced, and before each case a pedestal run ($\mu$=0) of 10$^4$ entries was simulated to extract both $Q_0$ and $\sigma_0$ of the pedestal gaussian.  
For every configuration 10$^3$ fake experiments were generated and the data were analyzed using three distinct methods: 
(a) the model independent occupancy (b) the model dependent fitting technique and (c) the DFT approach explained here. 
Now, for each toy experiment the value of $\Delta G$ was calculated:
\begin{align}
\Delta G = \frac{G - G_\mathrm{true} }{ G_\mathrm{true} },
\label{eq:bias}
\end{align} 
using all three gain determination routines. 
$G_\mathrm{true} $ is the true value of the gain and $G$ its estimation. 
These $\Delta G$ values were filled in three histograms, giving at the end of the story three different histograms with 10$^3$ entries each. 
 $\Delta G$ is of course the fractional difference from the true gain. 
 
 \begin{figure}[!t]
\centering
\includegraphics[width=7.5cm, height=5.25cm]{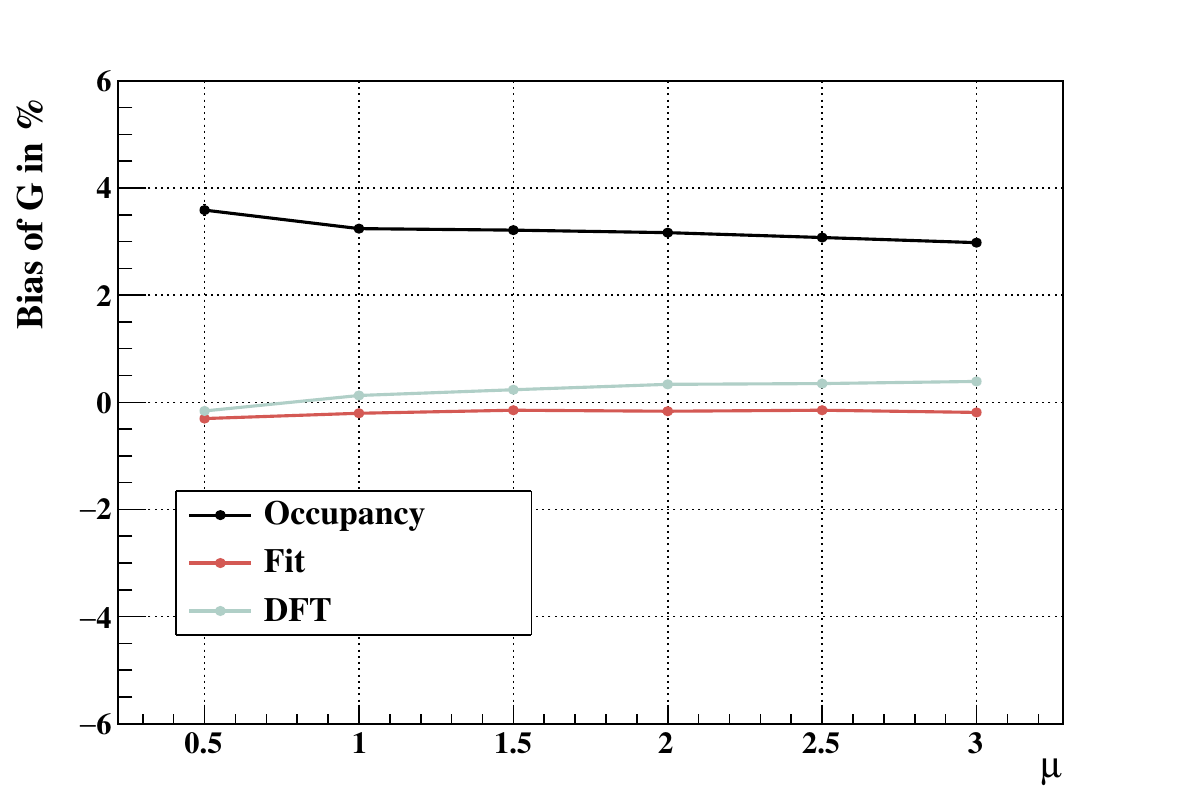} \\
\includegraphics[width=7.5cm, height=5.25cm]{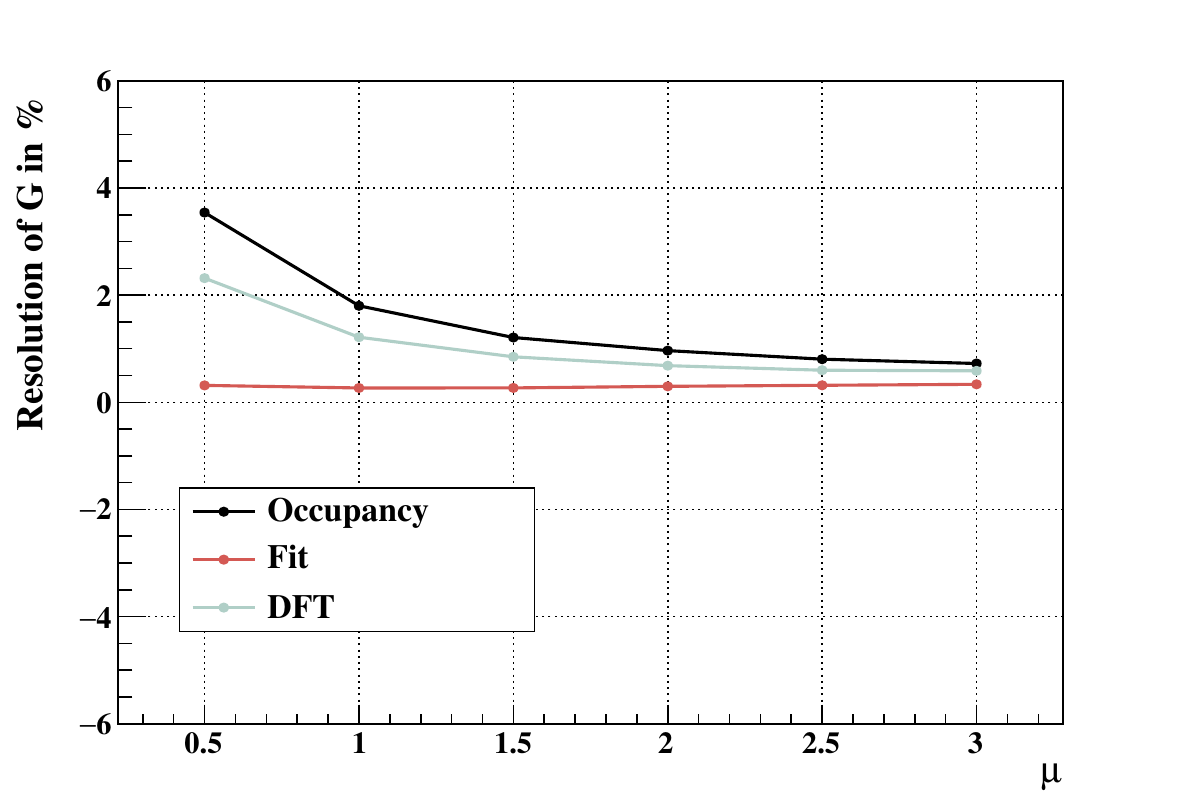} 
\caption{Bias (top) and resolution (bottom) in the determination of the gain using the three different methods.}
\label{fig:toys}
\end{figure}

Fig.~\ref{fig:toys} shows the results of this exercise in percentage. 
Top figure shows the mean value of the $\Delta G$ distribution (bias) as a function of the injected $\mu$. 
One sees that fitting and DFT have a very small and comparable bias of a few per mille. 
On the other hand, the occupancy deviates from $G_\mathrm{true}$ at a value of roughly $\sim$ 3~\%. 
This, of course, was to be expected from the performance of the algorithm to compute $\mu$, that was presented in Section~\ref{sec:est}. 

Bottom figure shows the standard deviation of the $\Delta G$ histogram (resolution). 
It is observed that occupancy and DFT offer a resolution in the determination of $G$ of a few per cent. 
The fit outperforms these methods giving a very small sigma, but has the disadvantage that one has to pick a specific SPE model.
Once the parametrization is not valid, these results are expected to degrade. 
On the other hand, the occupancy and DFT methods are model independent and can be used in cases where an SPE response function is not available. 
Additionally, we should mention that DFT improves over the occupancy offering an unbiased method to calculate $G$ in a wide range of PEs. 
Also, to check that the method is general, we did a similar MC study but instead of the model of eq.~\eqref{eq:polya}, we used Smirnov's model. 
The results were more or less the same. 

We must repeat that the method proposed here for gain calibration, leans on the scaling factor $\lambda$ between $| \tilde S_R(k) | $ and $| \tilde B(k) | $, eq.~\ref{eq:la}.
As it was shown, signal and background are more separated in the inverse Fourier space, than they are in the usual charge range. 
Note also, that the DFT technique, detailed in this publication, has been implemented using a \texttt{C++/ROOT} software~\cite{root}.
It has been committed to a public \texttt{git-hub} repository that the interested reader can access and download~\cite{git}. 
There are several simple examples describing how things work in the making.  

%
%

\section{Data analysis}
\label{sec:data}

In this section we analyzed data taken with a Hamamatsu R1408 PMT model. 
The R1408 PMTs were originally used in the IMB detector~\cite{IMB} and recently in the Double Chooz experiment~\cite{DC}. 
They are known for not having a sharp peak at the SPE position and their calibration through the original Bellamy \emph{et al.} method can be complicated.\footnote{%
In IMB the R1408 PMTs were calibrated by means of a variation of the occupancy method, Ref.~\cite{IMBcalib}. }
Here, we process data taken with an experimental apparatus, using all three algorithms described in previous sections. 

\subsection{Experimental apparatus}

\begin{figure}[!t]
\centering
\includegraphics[width=8.2cm, height=6.45cm]{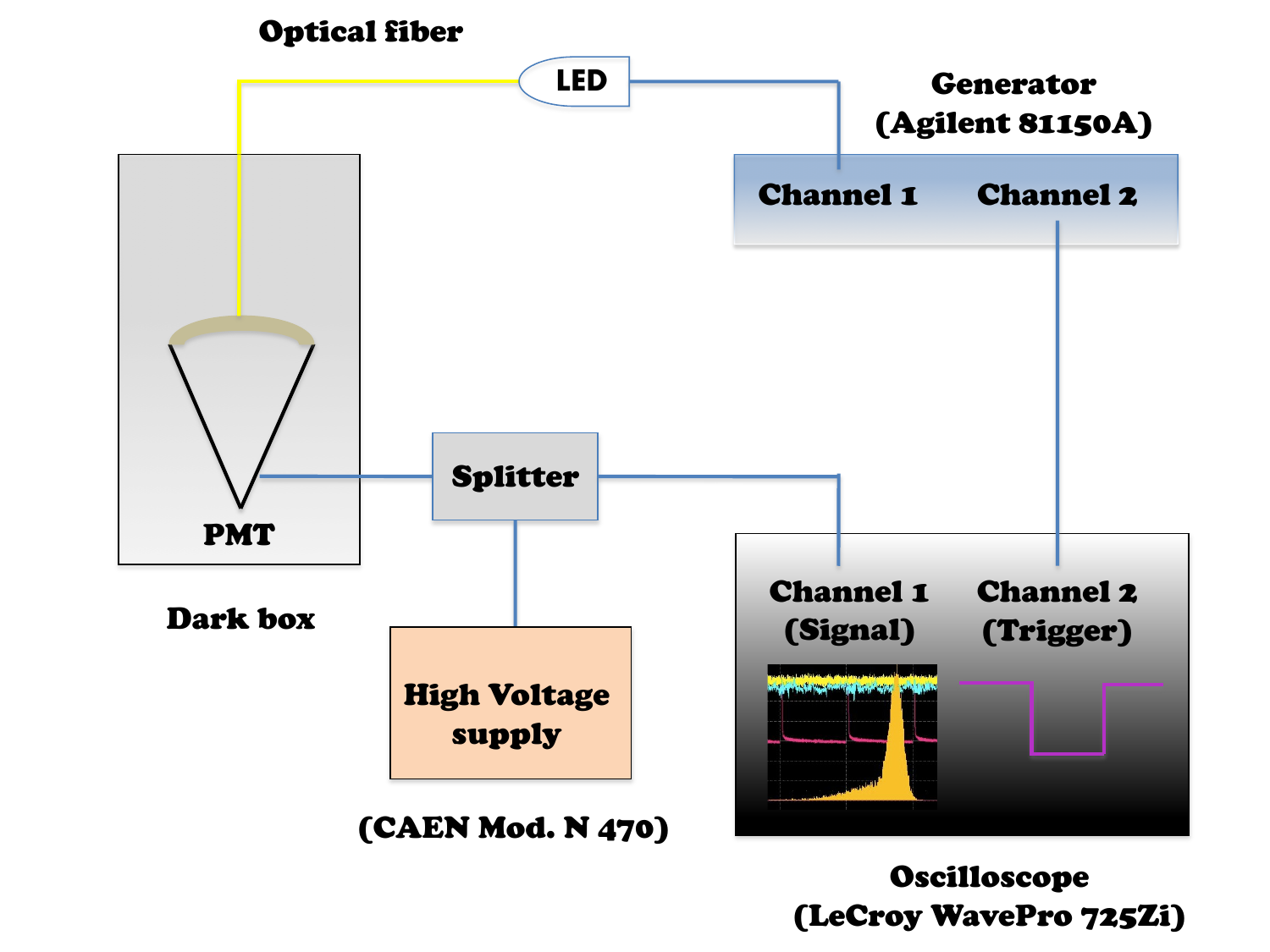} 
\caption{Pictorial representation of the PMT testing apparatus.}
\label{fig:setup}
\end{figure}

The main features of the experimental apparatus needed for the absolute calibration of PMTs are well-known and, more or less, standard.
Most of the components we utilized for this purpose are graphically depicted in Fig.~\ref{fig:setup}. 
As it is shown, the R1408 PMT was placed inside a dark box. 
Extra black silicon was used to ensure that the box was light-tight and the whole setup operated inside a small air-conditioned dark room. 
The temperature of the room was fixed at 21 $^\circ$C. 

The light pulses used to illuminate the PMT were created by a light emitting diode (LED) connected to a fast pulse generator (Agilent 81150A~\cite{agi}). 
The light was directed inside the box and onto the PMT through an optical quartz fiber (Thorlabs BFH48-600~\cite{fib}). 
A halo-like plastic support, attached to the PMT, was used to ensure that the fiber was always on the center of the photocathode and just touching it. 
The same support can be used to change the fiber's position on the photocathode if needed. 
All of the measurements were done with blue light, $ \lambda = 475$~nm, and the generator operated at 500~Hz. 
The width of the signal pulses were 20~ns.  
The signal from the PMT was separated by the input high voltage through a splitter and was driven to an oscilloscope LeCroy WavePro 725Zi~\cite{lecroy}. 

\begin{figure}[!t]
\centering
\includegraphics[width=7.5cm, height=5.05cm]{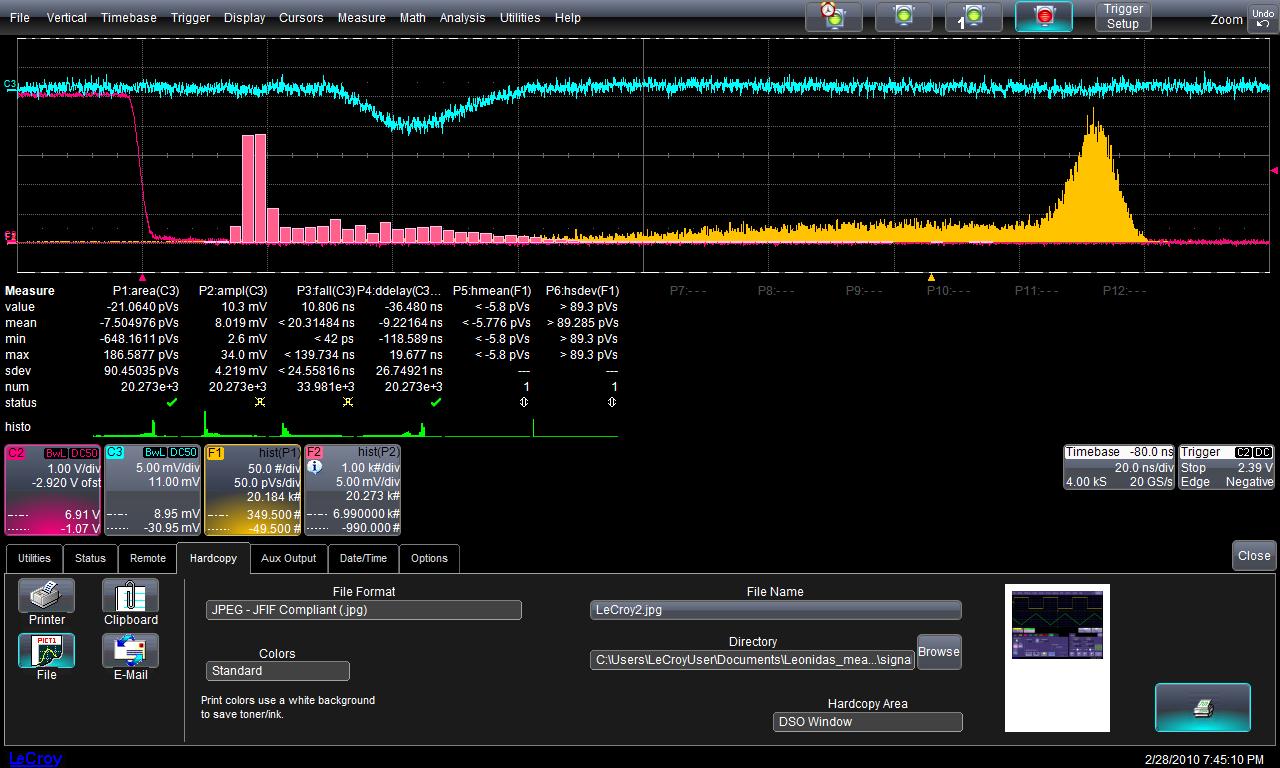} 
\caption{A screenshot from the LeCroy WavePro 725Zi oscilloscope.}
\label{fig:lecroy}
\end{figure}

All datasets were taken with the setup triggering on the generator's second, duplicated, channel sent to the oscilloscope's Channel 2.
This means that no threshold was set in the data acquisition and the charge recorded was integrated in a gate triggered by the generator.  
Fig.~\ref{fig:lecroy} shows a screenshot taken from the oscilloscope. 
The purple curve is the trigger sent by the generator and the cyan curve is the signal of the PMT. 
The two histograms, pink and yellow, refer to the voltage and the charge 
measured on the anode of the PMT respectively. 
In what follows we shall concern ourselves exclusively with the output charge on the oscilloscope; that is the yellow histogram. 
Of course, if no additional noise is present the two histograms are analogous. 

For the purposes of gain determination, the LED voltage was tuned such that the mean value of observed PEs would lie within the range of $\mu \simeq 0.5$--$3.0$. 
Note that for $\mu \geqslant 0.5$ the contributions from dark current can be neglected as explained in Ref.~\cite{Smirnov}. 
Additionally, for $\mu \leqslant 3.0$ one can clearly observe a pronounced pedestal peak. 
Actually, all three methods 
require the presence of the pedestal. 
The occupancy needs the peak to count the number of entries falling below the threshold ($N_T$). 
On the other hand, the $S_R(x)$ fitting technique needs a clear pedestal peak since then one can easily deconvolute it.
In particular it constraints the poissonian mean $\mu$ through the normalization, $\mathrm{e}^{-\mu}$, of the pedestal.
Last, for the DFT method $\mu$ should not be that large, since for very large values the approximation $\mathrm{e}^{ \mu \Re [ \tilde S(k)] }\simeq 1$ is expected to be violated. 


\subsection{Results}

To demonstrate that the gain determination methods are self-consistent and that they extract the correct values of $G$ (within their corresponding range of accuracies), 
several datasets were taken with varying light intensity; increasing slowly the LED voltage.
Since the same PMT is used, all three methods should output compatible numbers regardless of $\mu$. 
The pedestal might drift and change, depending on the stability of the setup, but the gain should remain stable. 
This is a powerful condition that can be used to cross-check the validity of results of PMT calibration. 

The fitting method offers an additional leverage. 
In particular, it allows for an accurate deconvolution of the SPE charge amplification probability distribution. 
This means that one can calculate detailed values for all the parameters of $S(x)$. 
Of course and (if all goes well) they should remain the same within errors; say within two or three $\sigma$s.

We took fourteen datasets of $\sim$ 2.5 $10^5$ entries each. Before each set a pedestal run of $10^4$ entries was also taken. 
This was used to find estimates for $Q_0$ and $\sigma_0$; as they are needed for all methods. 
The LED voltage was set to values that would correspond to a $\mu$ between roughly 0.5 and 3.0.\footnote{%
This was done by simply counting the zeros.}
This sample has been treated before using the occupancy and fitting methods Ref.~\cite{me1,me3}. 
We attempted here a re-analysis using all three techniques presented in this communication. 

\begin{figure}[!t]
\centering
\includegraphics[width=7.5cm, height=5.25cm]{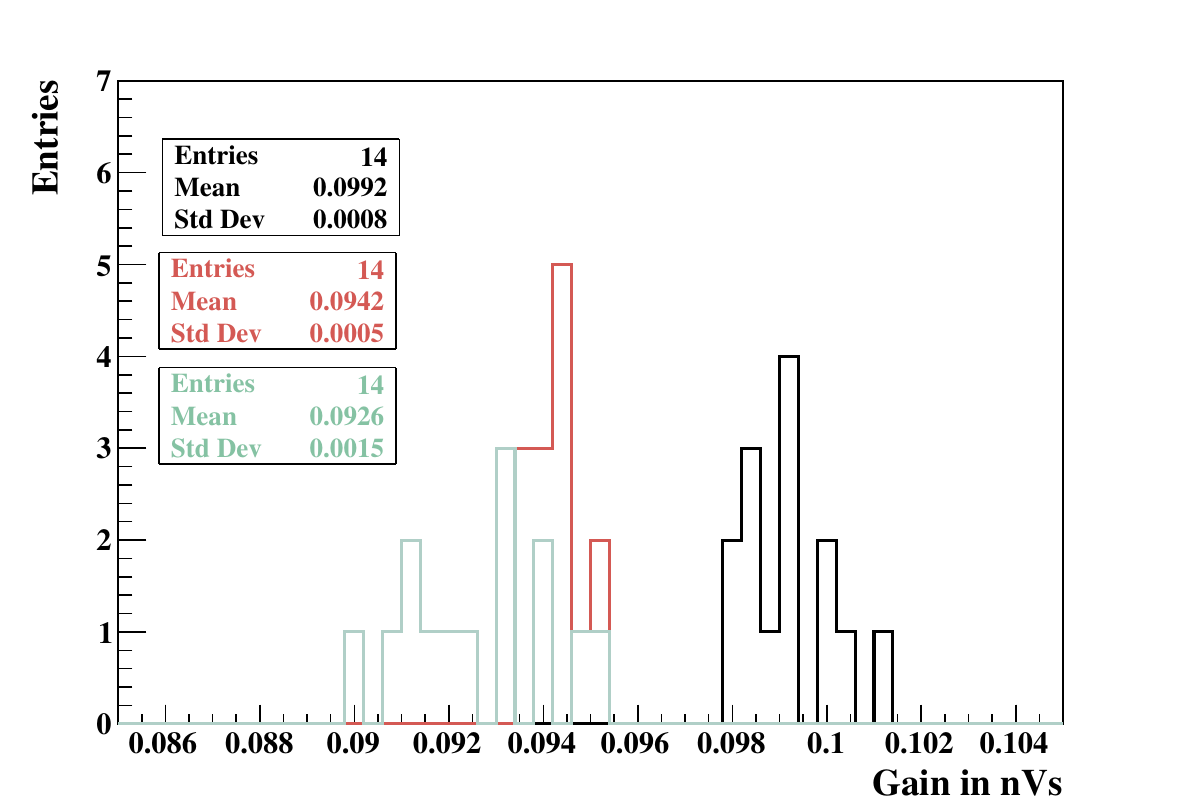}
\caption{Gain distributions for the  occupancy (black) and the fitting (red) and DFT (green) methods.}
\label{fig:money}
\end{figure}

For the fitting method, the gamma function model of eq.~\ref{eq:polya} was employed. 
The $S_R(x)$ distribution was difficult to solve analytically, and the numerical procedure of Ref.~\cite{me1} was used. 
Occupancy and DFT proceeded in a model independent way. 
Fig.~\ref{fig:money} shows the one dimensional distributions of the gain for the whole dataset of fourteen points. 
We used the same color convention as in Section~\ref{sec:gain}. 
The gain from the fitting  method  was calculated  using  the mean value of eq.~\eqref{eq:polya} and  the best-fit parameters of $w$, $\alpha$ and $\lambda$.
On the other hand, for the occupancy and DFT the gain was found employing eq.~\eqref{eq:gain}. 
Of course, $\mu$ was computed using the routines explained in the appropriate sections.

The black line (occupancy) is centered at $\sim$ 0.099 nVs with a dispersion of $\sim$ 1 \%. 
On the other hand, the red curve (fit) has a mean value of 0.0942 nVs with a very small standard deviation. 
The two distributions differ by roughly 5 \%, which is very close to the bias (in the occupancy method) reported by MC.\footnote{See the results of Section~\ref{sec:gain}.  }
The green histogram, that corresponds to the DFT procedure described in this publication, has a mean value very close to that of the fit. 
They disagree only by 1.7~\%, but nonetheless it has a rather significant width. 

The $\chi^2$/NDOF returned by the fit (which was always close to one) and the stability of the gain versus $\mu$, 
prompt us to believe that the model of eq.~\eqref{eq:polya} can characterize the R1408 PMT in a very accurate way. 
The DFT method on the other hand, can determine $G$ in an unbiased manner, albeit with less precision. 
Nonetheless it can be used in cases where a valid PMT parametrization is not available. 

%
%

\section{Outlook}
\label{sec:out}

In this article, we presented a model independent approach to determine the mean value of PEs ($\mu$) and the gain ($G$) of a photomultiplier tube. 
This new method is based on a Fourier analysis of the SPE charge spectrum. 
In particular, it leans on an inspection of the asymptotic behavior of the magnitude of the Fourier Transform $\tilde S_R(k)$. 
Important in this method is that the pedestal has smaller standard deviation than the SPE signal. 
Now, it was shown through MC samples that this procedure can provide $G$ in an unbiased way and with an adequate accuracy of a few percent. 
Data samples from a R1408 PMT were analyzed and the results are in good agreement with the conventional fitting method. 
This procedure can be used adequately in cases were a valid PMT model parametrization is not available for one reason or the other, 





%

%




\section*{Acknowledgements}
The data used in this publication were taken in the laboratory of Dr. M. A. Dracos and we wish to thank him for allowing us to use them for the purposes of this communication.

\end{document}